# Cosmic-ray test of a prototype detector array with SiPM-ASIC readout for the Advanced Multi-neutron Detector Array (AMDA)

Cheng Wang [1], Zaihong Yang [1*], Zhongtao Shen [2], Hao Liu [2], Jinning Li [1], Chengjun Zhang [2], Qite Li [1], Jiawei Bian [1], Zeyu Du [1], Kaijie Zhou [1]

(1. School of Physics and State Key Laboratory of Nuclear Physics and Technology, Peking University, Beijing 100871, China;

2. Department of Modern Physics, University of Science and Technology of China, Hefei 230026, China)

*Corresponding author: zaihong.yang@pku.edu.cn

**Abstract:** High-resolution and high-efficiency neutron detector arrays based on plastic scintillators are indispensable tools for investigating exotic nuclear structures and neutron correlations near the neutron drip line. A prototype detector array for the Advanced Multi-neutron Detector Array (AMDA) was constructed using BC408 plastic scintillators read out at both ends by multiple silicon photomultipliers (SiPMs) together with ASIC-based electronics. Position calibration and performance evaluation were conducted using cosmic rays. The results show that averaging the timing signals from multiple SiPMs coupled to the same end of each plastic scintillator bar significantly improves the timing and position resolutions of the detector unit. By averaging the signals from four SiPMs at one end, the best single-end timing resolution reached 93(2) ps and the best position resolution reached 0.98(2) cm. Key detector parameters, including the signal-propagation velocity and the attenuation length, were also determined. These results provide a sound technical basis for the future construction of large-scale multi-neutron detector arrays.

# 1. Introduction

Nuclei near the neutron drip line exhibit structural properties that differ markedly from those of stable nuclei, giving rise to phenomena such as neutron halos, clustering, and enhanced neutron-neutron correlations [1][2][3][4][5][6][7][8]. Studies of weakly bound nuclei are important not only for understanding nuclear structure and interactions under extreme isospin conditions, but also for constraining the properties of neutron-rich matter relevant to neutron stars [9][10].

Large-area neutron detector arrays based on plastic scintillators have become indispensable tools for studies of exotic nuclei near the neutron drip line. Representative examples include NeuLAND at GSI/FAIR [11], NEBULA at RIKEN [12][13], and MoNA at NSCL/FRIB [14], whose developments and scientific achievements have demonstrated the importance of combining large geometrical acceptance, high detection efficiency, and good timing and position resolution for measurements involving fast neutrons and multi-neutron final states. In China, major facilities such as the Heavy Ion Research Facility in Lanzhou (HIRFL), High-Intensity heavy-ion Accelerator Facility (HIAF) and Beijing Isotope-Separation-On-Line facility (BISOL, under planning) will provide important opportunities for studies of neutron-rich nuclei. This motivates the development of the Advanced Multi-neutron Detector Array (AMDA), a large-scale, highly granular multi-neutron spectrometer designed to provide high timing and position resolution and high detection efficiency.

AMDA is conceived as a large-scale multi-neutron detector array based on a repeated double-plane geometry. Each double plane consists of two orthogonal layers of plastic scintillator bars with dimensions of 3 cm × 3 cm × 200 cm, thereby enabling precise hit-position reconstruction and high sensitivity to multi-neutron events. Each scintillator bar is read out at both ends by an array of silicon photomultipliers (SiPMs), and the signals are processed by dedicated ASIC-based electronics. Compared with conventional photomultiplier-based designs, this highly integrated design is well suited for neutron detector systems comprising a large number of scintillator units.

SiPM-based fast timing and ASIC readout have been extensively investigated for time-of-flight positron-emission tomography (TOF-PET). Studies of the TOFPET2 ASIC have characterized its timing performance and demonstrated the influence of SiPM operating conditions and trigger settings in both individual-detector and multi-channel measurements [15][16]. Complementary studies have examined the timing performance of different scintillator–SiPM combinations and the role of fast readout electronics [17]. Charge-dependent corrections for leading-edge time walk have also been developed and evaluated for PET detectors [18]. These developments provide relevant background for the readout and timing-calibration methods employed in the present neutron-detector prototype.

In this work, we report on the construction and cosmic-ray tests of a prototype detector array for AMDA, consisting of four BC408 plastic-scintillator bars read out at both ends by multiple SiPMs, with the signals processed by dedicated ASIC-based electronics. This study extends our earlier prototype work [27] to independent multi-SiPM readout with ASIC-based electronics. Retaining the charge and timestamp of each sensor enables channel-level time-walk correction and a comparison of one-, two-, and four-SiPM timing combinations within the same detector setup. The aim of this study is to validate the detector-unit concept together with its associated readout electronics, and to establish practical calibration and analysis procedures for a future large-scale array. Using cosmic-ray muons, we determine key detector parameters, including the signal-propagation velocity, attenuation length, and time-walk correction coefficients, and evaluate the timing and position resolutions of the prototype array. Particular emphasis is placed on the effect of averaging timing signals from multiple SiPMs coupled to the same end of a scintillator bar. The results demonstrate that this multi-SiPM readout scheme significantly improves detector performance and provides a sound technical basis for the future construction of the full AMDA system.

The remainder of this paper is organized as follows: Section 2 describes the prototype detector design and the ASIC-based readout electronics. Section 3 presents the calibration and performance evaluation, including time-walk correction, position calibration, the determination of timing and position resolutions, and the light attenuation length. Finally, a summary of the results and prospects are given in Section 4.

## 2. Detector and electronics

### *2.1 Assembly and operational inspection of detection units*

BC408 plastic scintillator, characterized by a fast scintillation response and long attenuation length, is well suited for fast neutron detection [19]. A prototype neutron detector array was constructed using four BC408 plastic scintillator bars, each with dimensions of 2 cm × 2 cm × 100 cm, as shown in Figure 1(a). The prototype retains the bar geometry used in our earlier study [27], providing an established laboratory platform for evaluating the multi-SiPM readout, its ASIC-based electronics, and the calibration procedures. The planned full-size AMDA modules use scintillator bars with dimensions of 3 cm × 3 cm × 200 cm. Changing the bar length and cross section modifies light propagation, surface-reflection losses, and light collection, potentially affecting the effective attenuation length and the timing and position resolutions. The quantitative results reported here therefore apply to the tested prototype geometry; the performance of the full-size modules will be characterized separately using bars of the intended dimensions. Each scintillator bar was wrapped on all four sides with enhanced specular reflector (ESR) film, with no adhesive between the film and the scintillator surface. Owing to its high reflectivity (~98%) over the visible wavelength range and for a wide range of incident angles, the ESR wrapping helps improve the collection and transport uniformity of scintillation light within the detector unit.

The SiPMs mounted on carrier boards are optically coupled to both end faces of each scintillator bar using silicone grease for scintillation-light collection and analog-signal generation. As shown in Figure 1(b), each carrier board hosts four Hamamatsu S13360-6075 SiPMs arranged in a symmetric 2×2 configuration, with a total photosensitive area of 4 × (6 mm × 6 mm). Each SiPM is read out independently through a dedicated electronics channel, allowing event-by-event combination or comparison of both timing and charge information from different SiPM sensors on the same end of the bar.

For cosmic-ray muons traversing a 2 cm-thick BC408 scintillator, the typical energy deposition can be estimated to be about 4 MeV [20]. With a light yield of $\sim 10^4$ photons/MeV [19], this corresponds to the production of roughly 40,000 scintillation photons in the bar. The signal from each SiPM is thus estimated to correspond to several hundred photoelectrons. This approximate estimate assumes a uniform light distribution over the scintillator end face and uses a nominal peak photon-detection efficiency (PDE) of approximately 50% for the SiPM [21]. The BC408 emission peak at ~425 nm [19] lies within the high-PDE region of the SiPM response, whose maximum occurs near 450 nm [21]. No explicit spectral weighting was applied, and the detected photoelectron yield should therefore be regarded as an approximate estimate. Such a signal level is favorable for good timing performance, consistent with the reported dependence of SiPM timing resolution on detected light yield [22]. The timing and position resolutions reported here are determined directly from the experimental data and do not depend on this estimate.

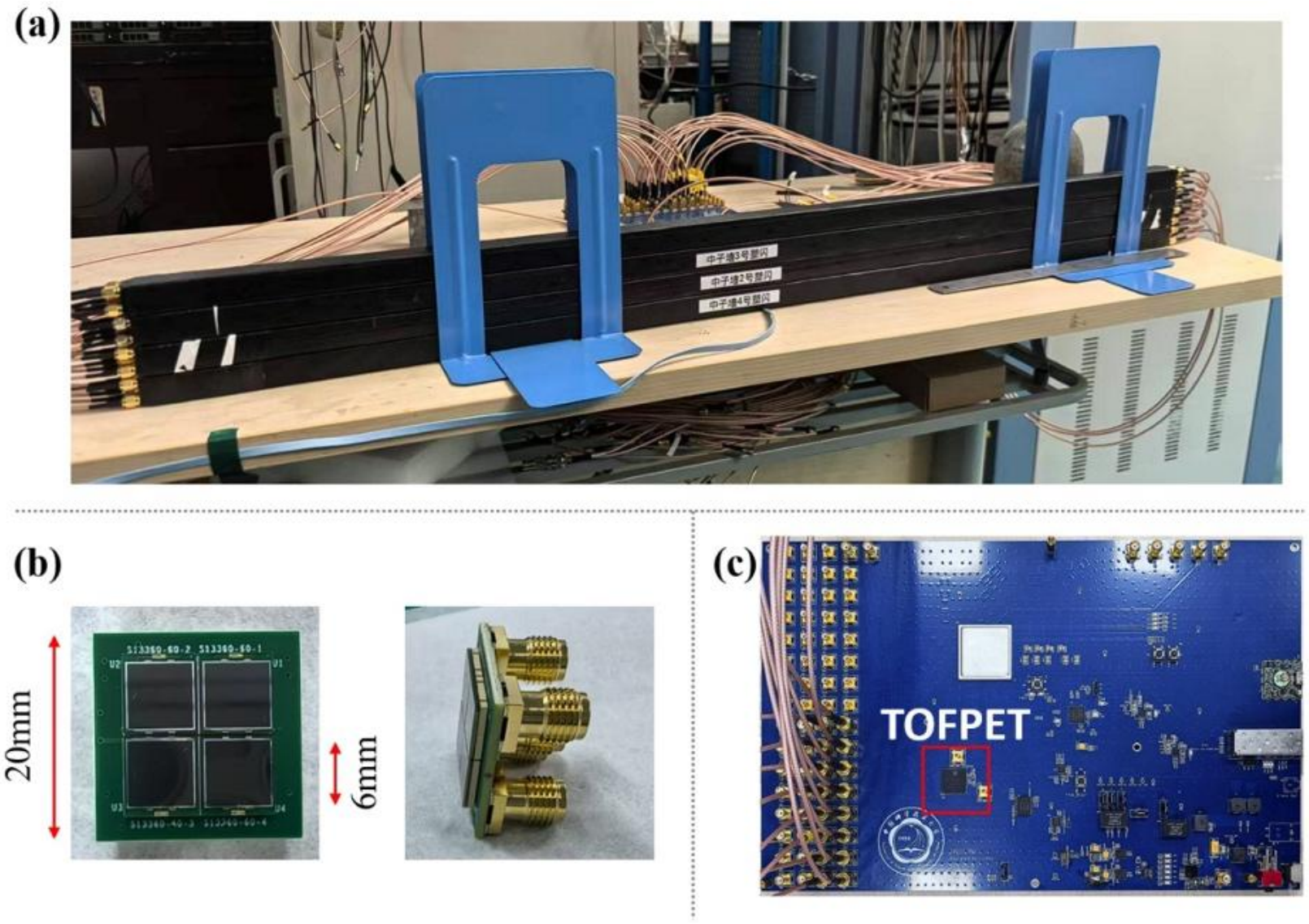

Figure 1: (a) Prototype array consisting of four parallel BC408 plastic scintillator bars, with signals from both ends transmitted to the data acquisition system via SMA cables. (b) Front and side views of a carrier board equipped with four S13360-6075 SiPMs arranged symmetrically in a $2 \times 2$ configuration. (c) TOFPET2C-based electronics, with SMA signal input connectors on the left and the Ethernet data-transmission port on the right.

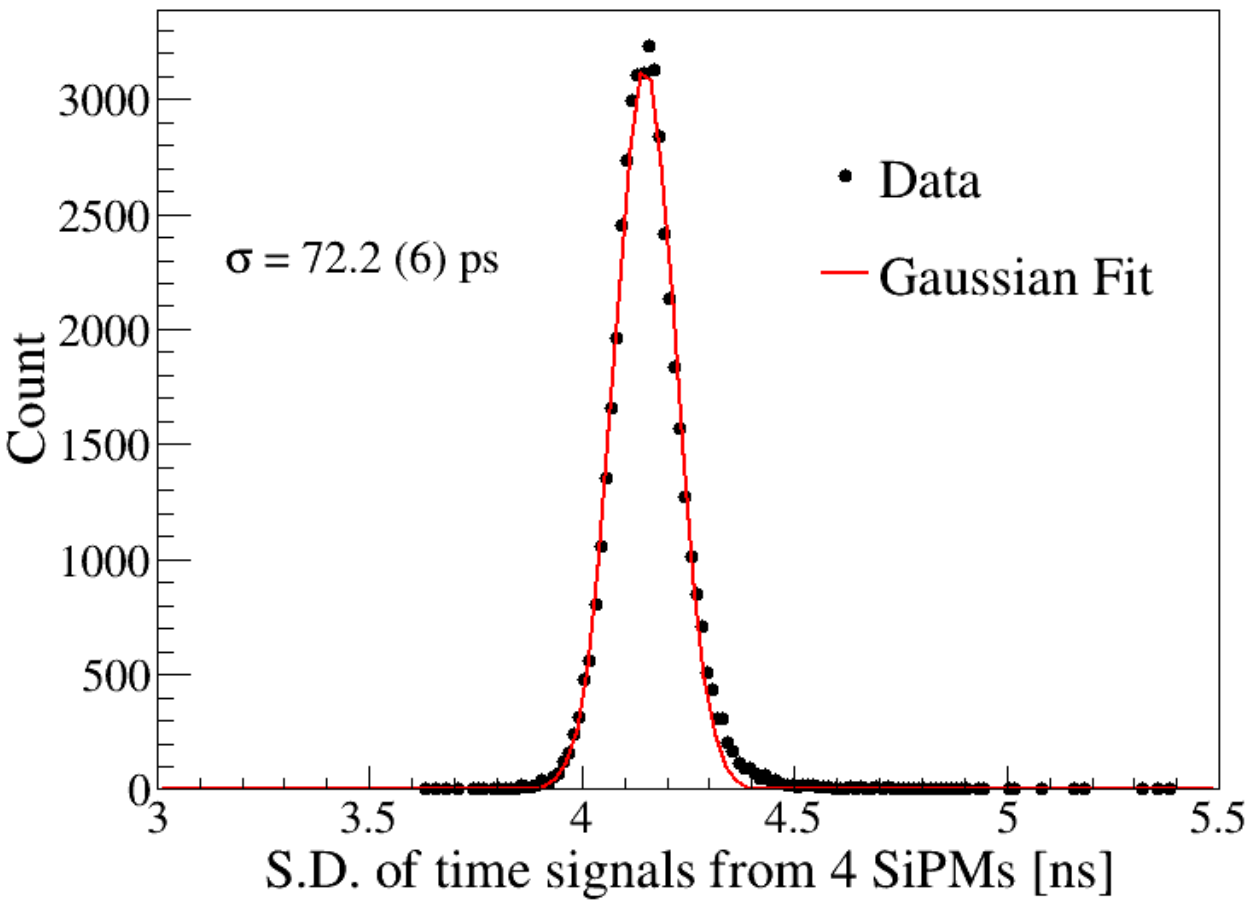

Figure 2: Distribution of the standard deviation (S.D.) of the timing signals from the four SiPMs on a carrier board, used to evaluate the operational consistency of the SiPMs. The black points are calculated from the measured data, and the red curve is the corresponding Gaussian fit.

Figure 2 shows the distribution of the standard deviation (S.D.) of the timing signals from the four SiPM channels on one carrier board, defined as $S.D. = \sqrt{\frac{1}{4}\sum_i (t_i - \bar{t})^2}$, where $t_i$ is the timestamp of the i-th SiPM at the same end of the bar and $\bar{t}$ is their mean. This distribution is used to evaluate the operational consistency of the four SiPMs. A reference $\sigma_s$ value can be established from measurements on carrier boards with verified good optical coupling, typically at the detector-module assembly stage. The Gaussian width of this distribution, $\sigma_s$, characterizes the event-to-event fluctuations of the diagnostic quantity S.D. In the example shown, the distribution is centered at approximately 4.2 ns and has a width of 72.2(6) ps. Neither quantity is the intrinsic timing resolution of the detector unit. In subsequent cosmic-ray calibration tests or physics experiments, a significantly increased $\sigma_s$ indicates degraded channel consistency, which may result from a deterioration in the mechanical alignment or optical coupling between the carrier board and the scintillator end face.

### *2.2 Readout electronics and DAQ logic*

A digital readout system based on the 64-channel TOFPET2C ASIC chip was developed for AMDA [23], as shown in Figure 1(c). Each channel of the TOFPET2C integrates a preamplifier (PA), a transimpedance amplifier (TIA), a time-to-digital converter (TDC), and a charge-to-digital converter (QDC), enabling simultaneous processing of the signal from each SiPM channel. After preamplification, the analog signal is split into two branches, which are sent respectively to a high-gain TIA and to a charge integrator. The TDC records the timestamp when the leading edge of the signal crosses a preset threshold, while the QDC integrates the signal charge within a fixed 290 ns window. According to the chip specifications [24], the intrinsic timing resolution is 30 ps and the measurable charge range is 2 − 1500 pC. A custom FPGA-based readout control module developed for AMDA is used for TOFPET2C configuration, data acquisition, and online processing, including temperature-drift compensation, dark-count suppression, and coincidence-event selection. Details of the electronics architecture and event-processing logic are described in Ref. [23]. The acquired data are then transferred to a host computer via Gigabit Ethernet for subsequent offline analysis.

The prototype array was tested using cosmic-ray muons. To effectively suppress random background, especially that arising from SiPM dark counts, a hardware coincidence trigger logic was implemented. For each detector unit, the four SiPMs at the left end were paired one-to-one with those at the right end. A pair-level trigger was generated when both SiPMs in any pair crossed the preset thresholds within a 30 ns coincidence window, adopted to provide margin against electronic jitter and time-walk effects. This window was adopted based on the optimization study in Ref.[23], which showed that a 20–30 ns window retains essentially all true coincidences while strongly suppressing uncorrelated dark counts. The pair-level triggers from all four detector units were then combined in a global OR to generate the DAQ trigger, and all 32 channels were read out within a common time window. The coincidence requirement was implemented to suppress uncorrelated single-SiPM dark counts. In the offline analysis, only events with a valid hit in all four detector units were retained. The cosmic-ray data were acquired over 40 hours, yielding ~47000 selected events with valid hits in all four detector units for the calibration and performance evaluation.

## 3. Calibration and performance test using cosmic rays

### *3.1 Correction of the time-walk effect*

The time-walk effect refers to the dependence of the measured leading-edge time on the signal amplitude. Because a fixed threshold is used in leading-edge timing, signals with lower charge cross the threshold later than those with higher charge, thereby degrading the detector's timing resolution. To correct for this effect, the difference between the measured time of flight (TOF) of cosmic rays between detector units and the corresponding theoretical value was analyzed as a function of the signal charge. The theoretical $TOF_f$ is obtained from the fitted track as:

$$TOF_f = \frac{d}{c \cdot cos\ \theta} \tag{1}$$

where $d$ is the distance between two detector units and $\theta$ is the angle between the fitted cosmic-ray track and the vertical direction, as illustrated in Figure 3.

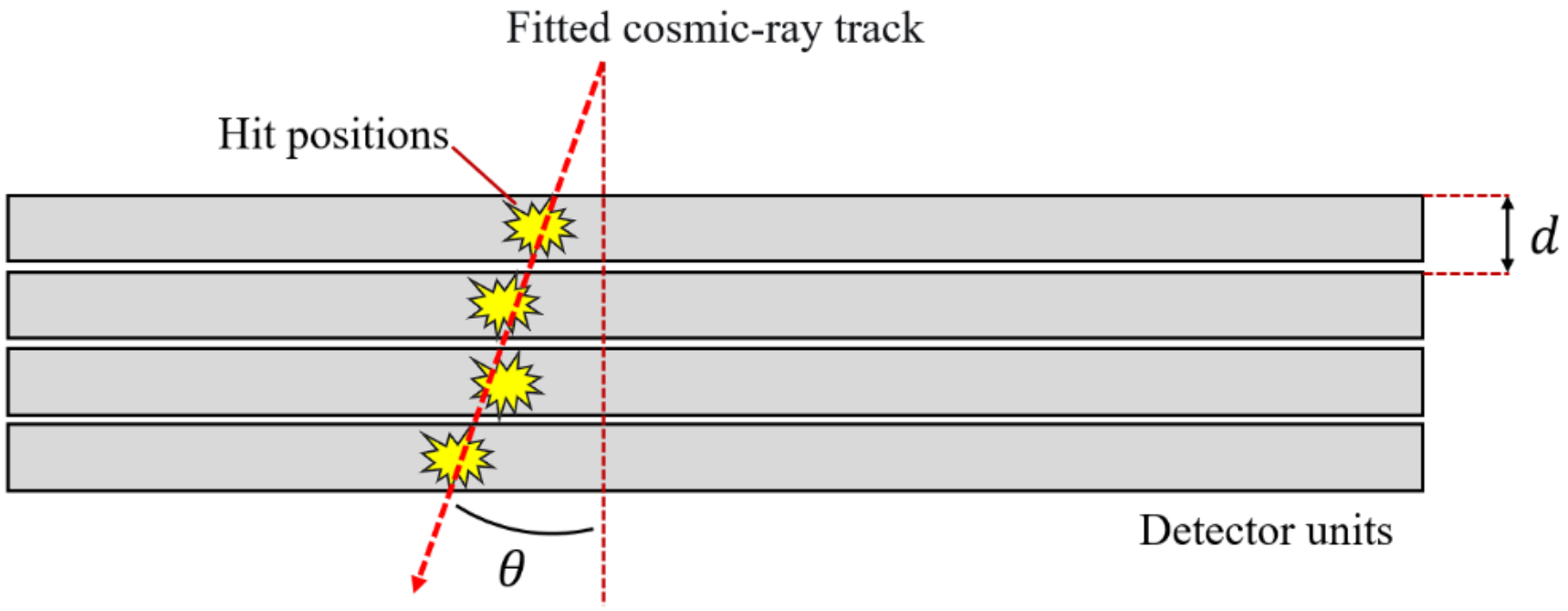

Figure 3: Schematic illustration of cosmic-ray muons crossing the prototype array. The four detector units are arranged with equal spacing $d$. The muon track is reconstructed from the hit positions on the four units, with $\theta$ denoting the angle between the track and the vertical direction. The time of flight between adjacent detector units is given by $TOF_f = \frac{d}{c \cdot cos\ \theta}$, where $c$ is the speed of light.

The time-walk correction is described by the empirical function [18]:

$$T_{slew} = T - \frac{p}{\sqrt{Q}} \tag{2}$$

where $T$ is the original time signal, $T_{slew}$ is the corrected time, $Q$ is the signal charge, and $p$ is the walk coefficient. In the present analysis, the time $T$ and charge $Q$ entering Eq. (2) are those of an individual SiPM channel, and all channels belonging to the same detector unit were assumed to share a common value of $p$, while different detector units were allowed to have different coefficients.

An iterative offline analysis procedure was developed to determine the time-walk correction parameters. In each iteration, the trajectories of cosmic rays crossing the array were fitted using the recorded hit positions of all detector units (see Section 3.3), and the timing signals from one detector unit were used as a reference to correct time-walk effects for the other units. The roles of the reference and target units were then exchanged in the next iteration. This procedure was repeated until the single-channel timing variation between successive iterations fell below 30 ps for all channels. The time-walk effect here is characterized by the dependence of $\Delta TOF$ on the signal amplitude, where $\Delta TOF = TOF_m - TOF_f$. Here the measured time of flight between detector units $i$ and $j$ is defined as $TOF_m = T_i,m - T_{j,m}$ where $T_{i,m} = \frac{t_{i,l} + t_{i,r}}{2}$ is the average of the two end times of detector unit $i$, and $TOF_f$ is calculated from the fitted track using Eq. (1). Figure 4 shows this dependence before and after time-walk correction.

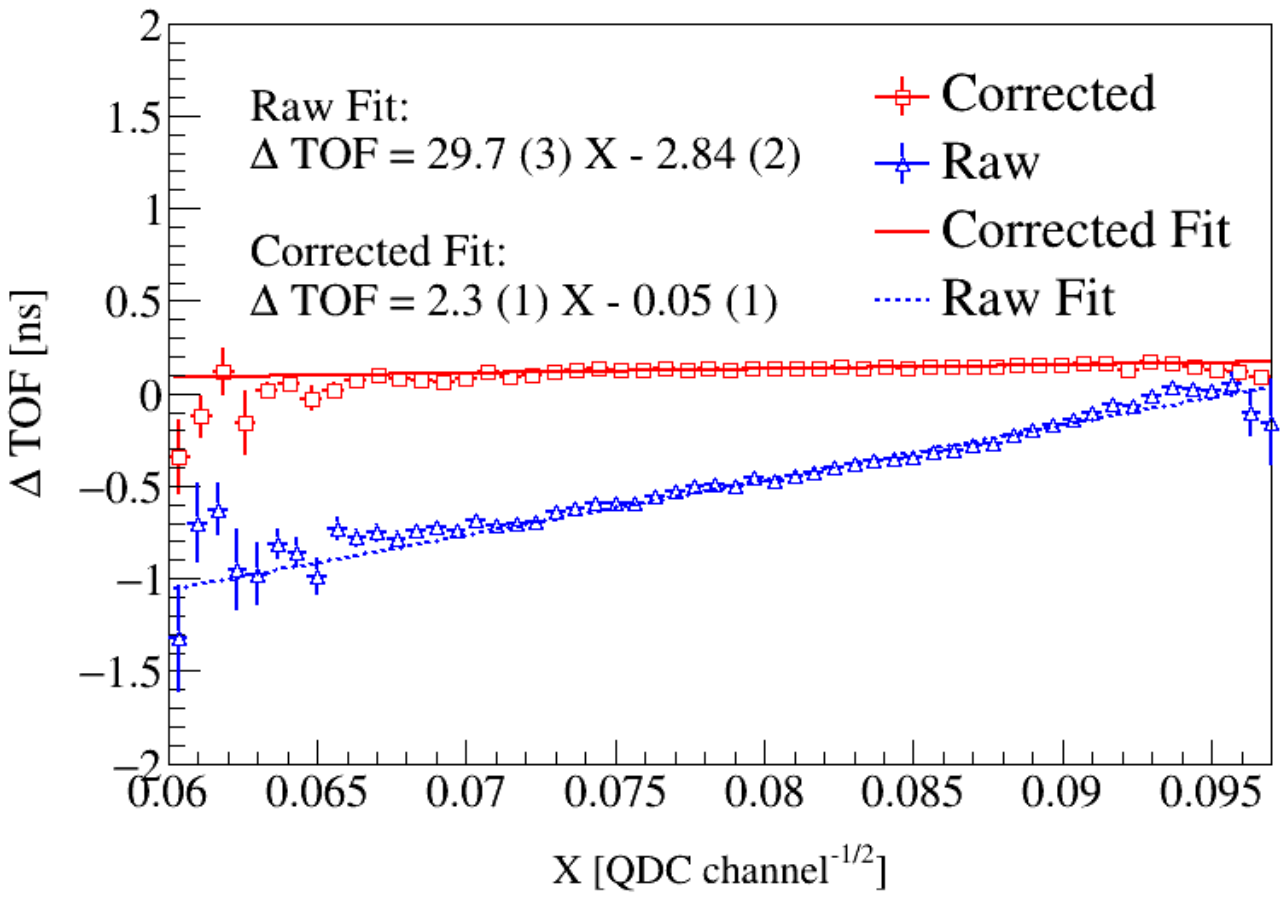

Figure 4: Dependence of the time-of-flight residual $\Delta TOF = TOF_m - TOF_f$ on the charge-dependent variable X for detector unit #1 before (blue triangles) and after (red squares) time-walk correction. The horizontal variable $X$ is the sum of inverse square roots of the measured channel charges $X = \Sigma_i \left(\frac{1}{\sqrt{Q_i}}\right)$, where $Q_i$ is the measured charge of SiPM channel $i$, expressed in QDC channels. The blue dotted and red solid lines show the corresponding linear fits before and after correction, respectively.

### *3.2 Position calibration*

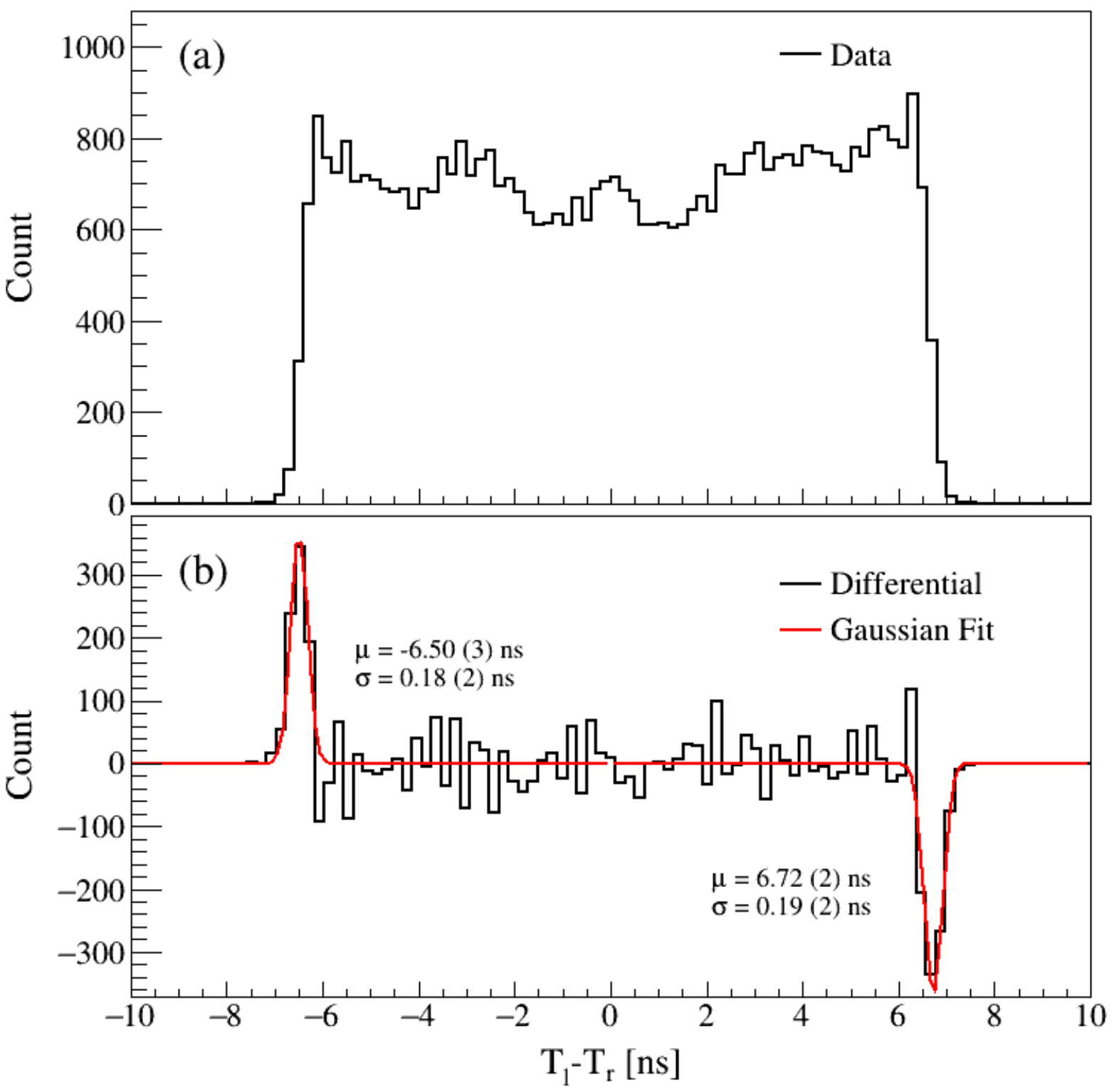

Figure 5: Differential method used for calibrating the signal propagation velocity along the detector unit (detector #3 shown as an example). (a) Distribution of the time difference $T_l - T_r$ between signals from the two ends of a detector unit. (b) Differential distribution derived from panel (a), where the two Gaussian-fitted peaks correspond to the two ends of the detector unit, respectively.

The hit position $x$ of a cosmic ray on a detector unit can be determined from the time difference $T_l - T_r$ between the signals measured at the left and right ends of the scintillator bar:

$$x = v \cdot \frac{T_l - T_r}{2} + x_{offset} \tag{3}$$

where $v$ is the effective propagation velocity of the scintillation signal along the detector unit, and $x_{offset}$ is a constant offset arising from the SiPMs and the readout electronics. In the present setup, $x_{offset}$ is typically less than 1 cm.

The propagation velocity $v$ was calibrated using the differential method, as shown in Figure 5. The distribution of the time difference $T_l - T_r$ is differentiated, and the two resulting peaks correspond to the two ends of the bar. The separation of these two peaks, together with the known bar length, gives the effective propagation velocity. The same procedure, including the treatment of the end regions, was used in Refs. [25] and [26]. In the present setup, four SiPMs were installed at each end of the scintillator bars, so the timing values $T_l$ and $T_r$ could be obtained either from a single SiPM signal or from the average of multiple SiPM signals at the corresponding end of the detector unit. The results for $N = 1, 2,$ and $4$ are summarized in Table 1, where N denotes the number of SiPMs used at one end in the timing analysis. For $N = 1$ and $2$, the SiPMs were chosen arbitrarily rather than by selecting the best-performing channels. This is justified by the consistency check of the four channels described in Section 2.1, which showed that the four SiPMs at the same end operate with comparable performance. All possible combinations were also analyzed and the resulting resolutions deviate by less than 5% from those obtained with the chosen subsets. The results show good consistency among the different combinations.

**Table 1: Signal-propagation velocity $v$ for each detector unit for N=1, 2, and 4, where N denotes the number of SiPMs used at each end of the detector unit in the timing analysis.**

| Detector Unit | $v(1)$ [cm/ns] | $v(2)$ [cm/ns] | $v(4)$ [cm/ns] |
| --- | --- | --- | --- |
| #1 | 15.3 ± 0.2 | 15.0 ± 0.2 | 15.1 ± 0.2 |
| #2 | 15.5 ± 0.2 | 15.2 ± 0.2 | 14.8 ± 0.2 |
| #3 | 15.1 ± 0.2 | 15.2 ± 0.2 | 14.9 ± 0.2 |
| #4 | 14.8 ± 0.2 | 14.8 ± 0.2 | 14.7 ± 0.2 |

In addition, Monte Carlo simulations were performed to estimate the systematic uncertainty of the differential calibration method. In the simulation, the hit position on each bar is defined by the intersection of a generated cosmic-ray track with the bar, and the arrival times at the two ends are computed from the geometrical path length divided by an effective signal-propagation velocity, with a Gaussian smearing applied to account for the timing resolution. The simulation is used to extract the proportionality factors used in the resolution analysis. As shown in Figure 6, the calibrated velocity exhibits a linear correlation with the true input value. Within the velocity range relevant to the present study, the differential method introduces a systematic uncertainty of about 1%, which is comparable to its fitting uncertainty.

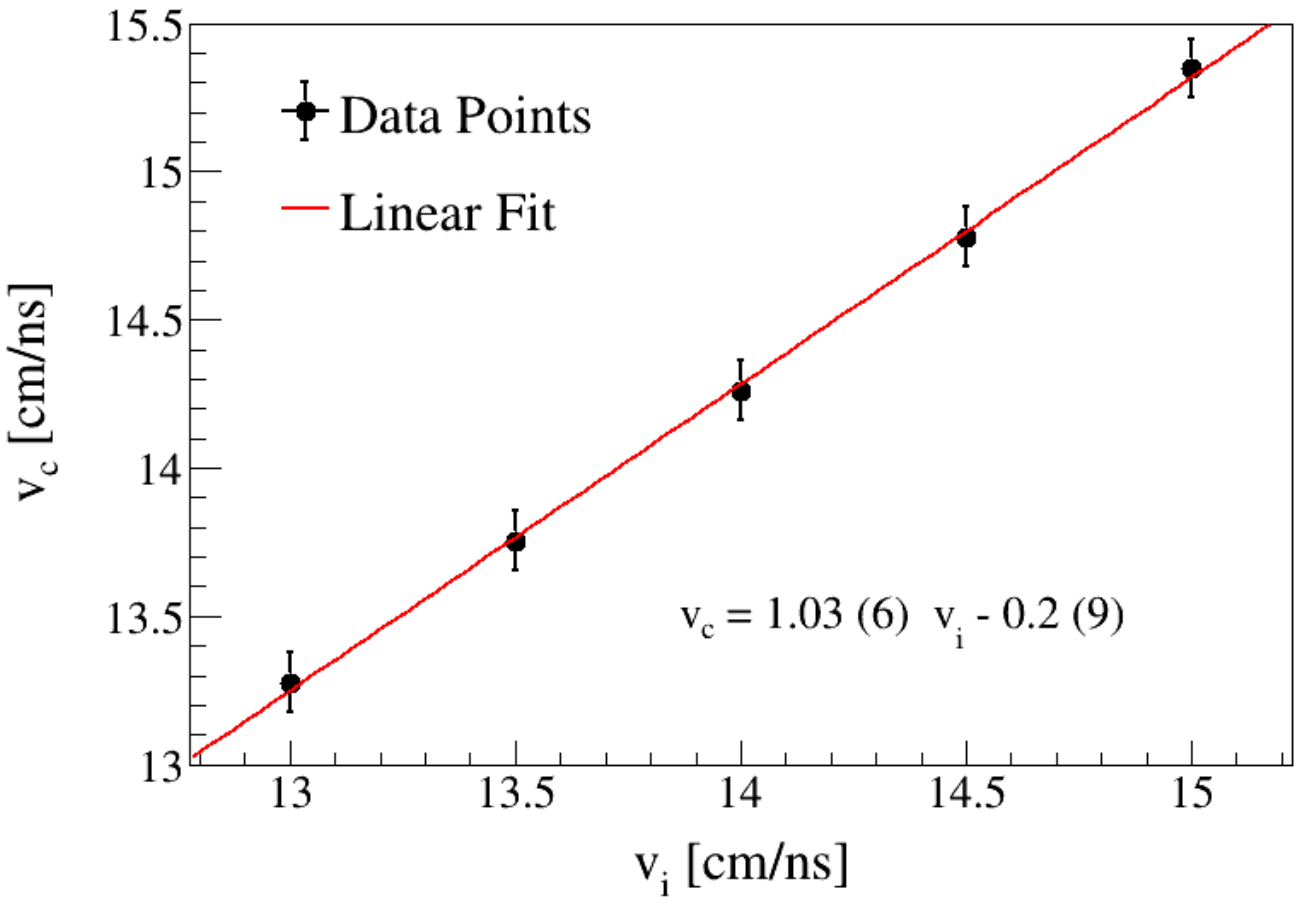

Figure 6: Relationship between the signal-propagation velocity used at the input in the Monte Carlo simulation ($v_i$) and the value calibrated using the differential method ($v_c$). The vertical error bars represent the uncertainties of the calibrated velocities obtained from the corresponding calibration fits. The linear fit (red line) indicates a strong linear correlation, with $R^2 = 0.9990$.

### *3.3 Time and position resolution*

When a cosmic-ray muon traverses all four detector units, its trajectory can be reconstructed by a linear fit to the four measured hit positions. The position resolution of an individual detector unit can then be evaluated from the residual $x_{res}$, defined as the difference between the measured hit position $x_m$ and the value predicted by the fitted track $x_f$, as illustrated in Figure 7. All four detector units, including the unit under study, are included in the fit. The $x_{res}$ distribution is well described by a Gaussian function, as shown in Figure 8. An angle-binned analysis showed modest variations in the residual distributions, with changes in the fitted widths of approximately 10% or less and shifts in the residual means generally of order 0.1 cm or smaller over the investigated angular range. The conversion between the fitted residual width and the intrinsic position resolution was determined using Monte Carlo simulations, following the procedures described in Refs. [25][26]. In the simulation, a known intrinsic resolution was applied as a smearing to the hit positions, and the same track-fitting and residual-analysis procedures used for the data were applied. The conversion is expressed as $\sigma_{x,i} = C_i \sigma_{res,i}$, where $\sigma_{res,i}$ is the fitted Gaussian residual width, $\sigma_{x,i}$ is the intrinsic position resolution, and $C_i$ is the conversion factor for detector unit *i*. The resulting factors for the four detector units are 1.738, 1.137, 1.140, and 1.742.

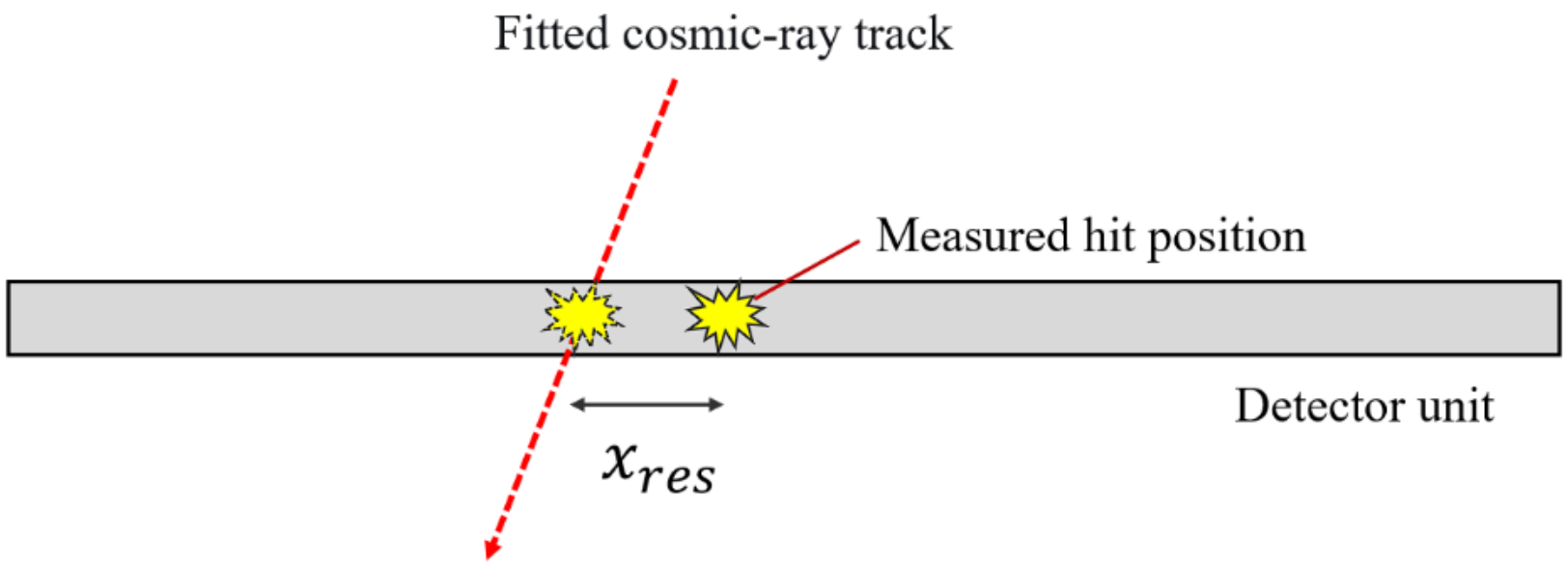

Figure 7: Schematic illustration of the residual $x_{res}$ between the measured hit position and the position predicted by the fitted track, defined as $x_{res} = x_m - x_f$.

For the analysis with multiple SiPMs, the timing signals from $N$ SiPMs at one end of the detector unit were approximated as $N$ independent measurements of the scintillation signal. Under this assumption, the dependence of the squared position resolution on the number of SiPMs is expected to follow:

$$\sigma_x^2(N) = \frac{A}{N} + B \tag{4}$$

where $A$ describes the contribution reduced by averaging the SiPM timing signals, and $B$ is an N-independent term arising from the intrinsic uncertainty of the system. Within this model, the single-SiPM variance is $A + B$, and both parameters have units of $\text{cm}^2$. As shown in Figure 9, $\sigma_x^2(N)$ exhibits an approximately linear dependence on $1/N$ for all detector units, indicating that the position resolution improves systematically as more SiPM signals are combined. The fit yields $B = -0.1(2), -0.04(3), +0.10(7), +0.0(2)\ \text{cm}^2$ for the four units, respectively. All four values are consistent with zero within the fit uncertainty. Thus, the observed 1/N dependence is consistent with an improvement dominated by averaging the SiPM timing signals.

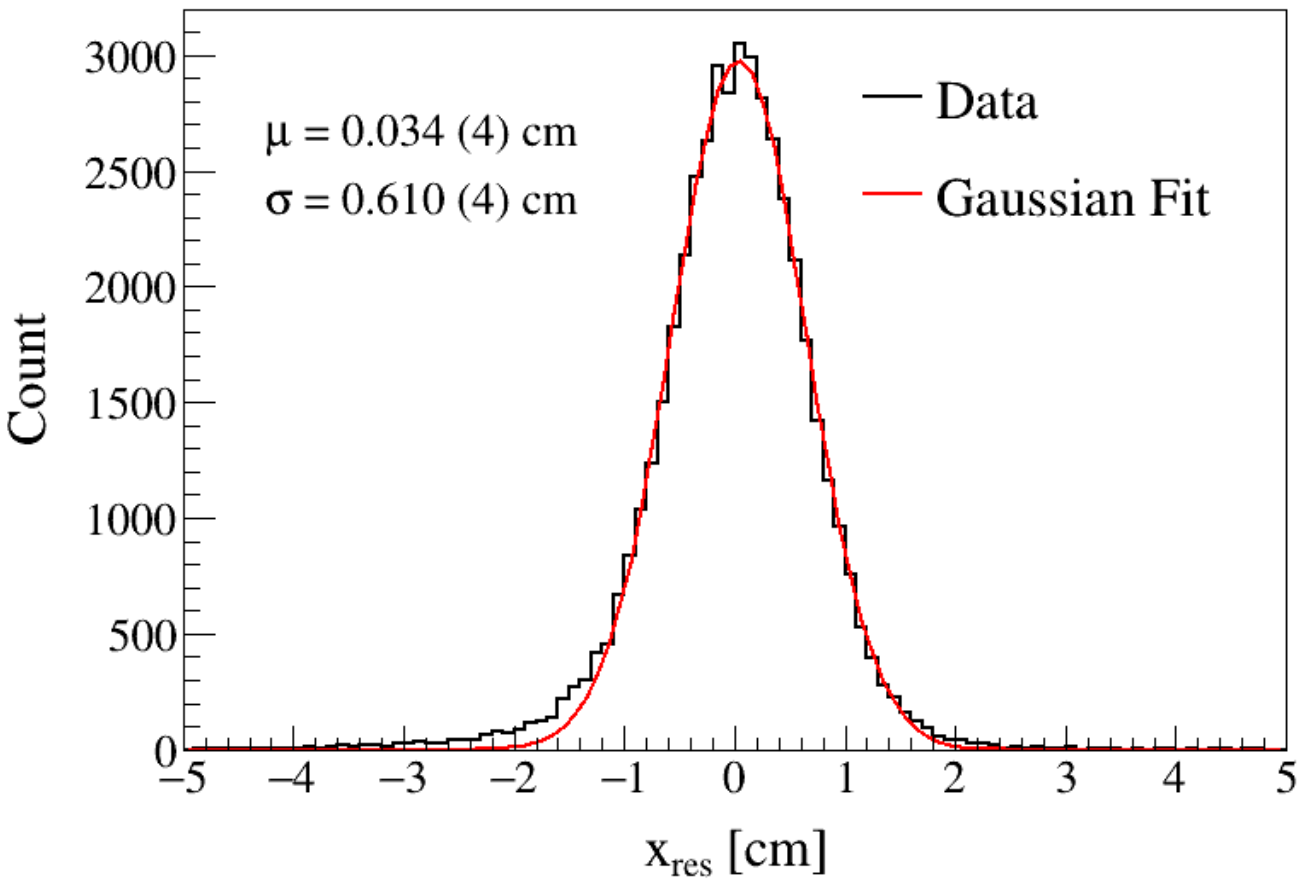

Figure 8: Gaussian fit to the distribution of position residuals ($x_{res}$) for detector unit #1. The uncertainties quoted with the fitted mean and width are the Gaussian-fit parameter uncertainties; no separate bin-error bars are drawn. The conversion factor between the fitted residual width $\sigma$ and the intrinsic detector resolution was determined from Monte Carlo simulation.

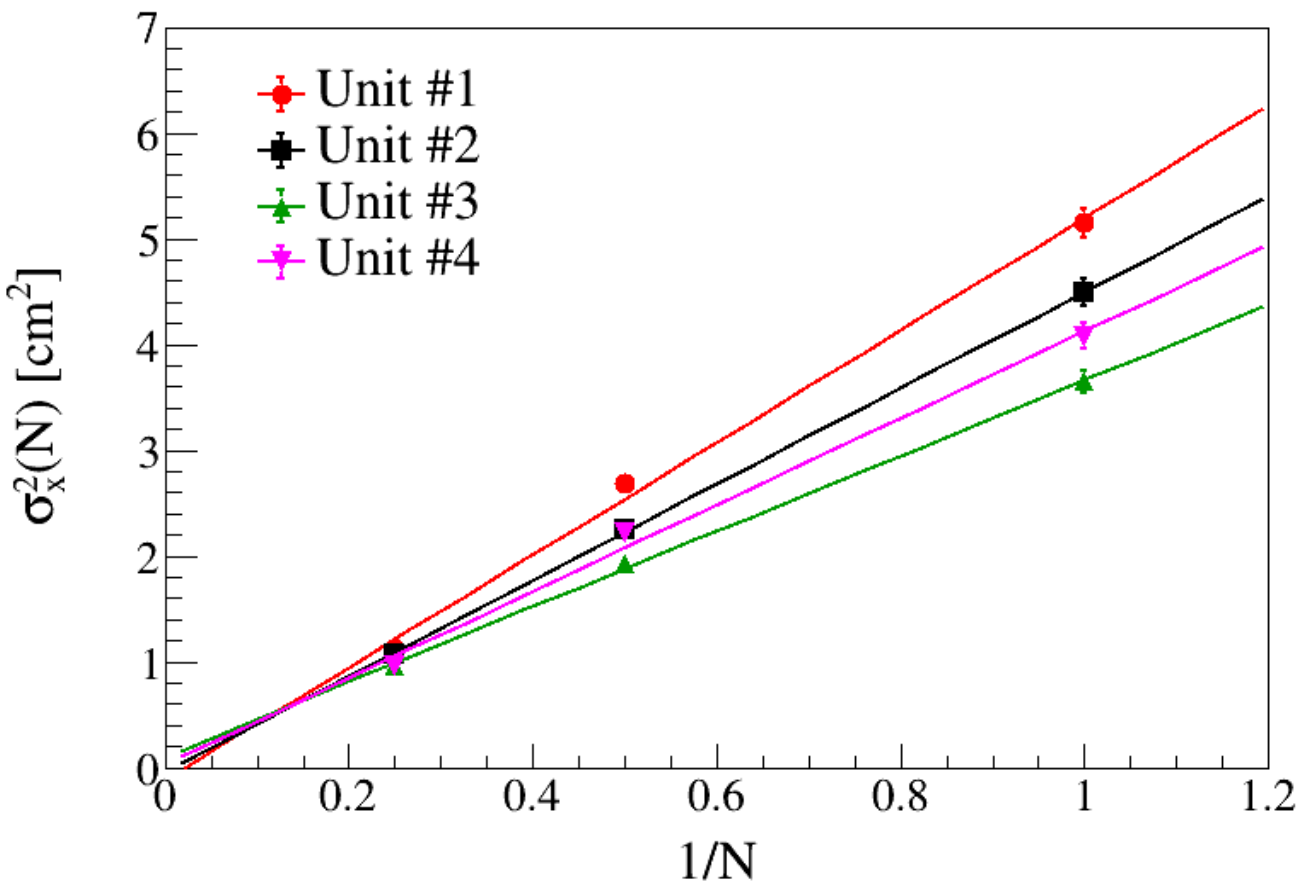

Figure 9: Squared position resolution $\sigma_x^2(N)$ as a function of $1/N$, with $N$ being the number of SiPMs used for timing averaging at each end of a detector unit. The error bars represent the statistical uncertainties. The lines show fits using Eq. (4).

Assuming equal and independent timing uncertainties at the two ends, the single-end timing resolution was derived from the calibrated propagation velocity and the position resolution using $\sigma_t = \sqrt{2}\sigma_x/v$. The final position and timing resolutions are summarized in Tables 2 and 3, respectively. By averaging the timing signals from four SiPMs at each end of the detector unit, the single-end timing resolution is improved to below 100 ps, and the best position resolution is better than 1 cm. The hit position is reconstructed from the end-time difference after charge-dependent time-walk correction. The charge ratio provides additional position information (see below) and could be incorporated into a joint estimator. The potential improvement from such a combination, which depends on the charge-ratio fluctuations and their correlations with the corrected time difference, was not evaluated in the present study.

The position dependence was also examined by dividing the events into intervals of $(T_l - T_r)$. The position-binned analysis shows variations in the residual width of up to approximately 20% among the sampled regions, with broader distributions in some of the outer regions. This behavior is consistent with position-dependent light transport: for hits closer to one end, the light reaching the opposite end travels a longer distance and may experience greater attenuation and a broader arrival-time distribution. The resolutions quoted in Tables 2 and 3 were extracted from the full selected cosmic-ray sample and therefore characterize the overall performance under the present test conditions. The comparable results obtained for all four detector units demonstrate good reproducibility of the detector performance and support the scalability of the present design for a future large-scale array.

**Table 2: Position resolution $\sigma_x$ for each detector unit for N=1, 2, and 4, where N denotes the number of SiPMs used at each end of the detector unit in the timing analysis**

| Detector Unit | $\sigma_x(1)$ [cm] | $\sigma_x(2)$ [cm] | $\sigma_x(4)$ [cm] |
| --- | --- | --- | --- |
| #1 | 2.27 ± 0.03 | 1.64 ± 0.03 | 1.06 ± 0.02 |
| #2 | 2.12 ± 0.03 | 1.50 ± 0.02 | 1.04 ± 0.02 |
| #3 | 1.91 ± 0.03 | 1.39 ± 0.02 | 0.98 ± 0.02 |
| #4 | 2.02 ± 0.03 | 1.49 ± 0.02 | 0.98 ± 0.02 |

**Table 3: Single-end timing resolution $\sigma_t$ for each detector unit for N=1, 2, and 4, where N denotes the number of SiPMs used at each end of the detector unit in the timing analysis.**

| Detector Unit | $\sigma_t(1)$ [ps] | $\sigma_t(2)$ [ps] | $\sigma_t(4)$ [ps] |
| --- | --- | --- | --- |
| #1 | 209 ± 4 | 155 ± 3 | 99 ± 2 |
| #2 | 194 ± 4 | 140 ± 3 | 99 ± 2 |
| #3 | 179 ± 4 | 130 ± 3 | 93 ± 2 |
| #4 | 193 ± 4 | 142 ± 3 | 95 ± 2 |

### *3.4 Light attenuation length*

The attenuation length of the optical signal along a detector unit reflects its light-transport performance. As the scintillation light propagates through the detector unit, its intensity decreases due to absorption in the scintillator and losses associated with the wrapping materials, following an exponential dependence on the propagation distance. The signal charges $Q_l$ and $Q_r$ measured by the SiPMs at the left and right ends of the detector unit can thus be written as:

$$Q_l = c_l E_0 \mathrm{e}^{-\frac{x}{\lambda}}, Q_r = c_r E_0 \mathrm{e}^{-\frac{L-x}{\lambda}} \tag{5}$$

where $c_l$, $c_r$ are the SiPM gain constants, $E_0$ is the energy deposited by the incident cosmic ray, $L = 1$ m is the total length of the detector unit, and $x$ is the cosmic-ray hit position. Taking the logarithm of the charge ratio gives

$$\ln\left(\frac{Q_l}{Q_r}\right) = -\frac{2}{\lambda}x + c \tag{6}$$

where $c$ is a constant. In the present analysis, since four SiPMs were installed at each end of the scintillator bar, $Q_l$ and $Q_r$ were taken as the sums of the four SiPM charge values at the corresponding ends. As shown in Figure 10, the effective attenuation length $\lambda$ was obtained from a linear fit to the centroids of the $\ln(\frac{Q_l}{Q_r})$ distributions in successive hit-position intervals. The nominal fit was restricted to the central 80 cm of the bar, excluding 10 cm at each end to reduce the influence of end-region light-transport effects. The sensitivity to the fitting range was assessed by repeating the fits over the central 70 and 60 cm intervals, which changed the extracted attenuation lengths by 3% relative to the nominal results. Table 4 lists the nominal attenuation lengths and their statistical fit uncertainties; the additional fit-range dependence of approximately 3% is not included in those uncertainties. The extracted values characterize the effective light attenuation in the assembled detector units. The results for the four detector units consistently give attenuation lengths of about 250 cm, which is comparable to those reported for similar plastic-scintillator detector systems [25][26][27].

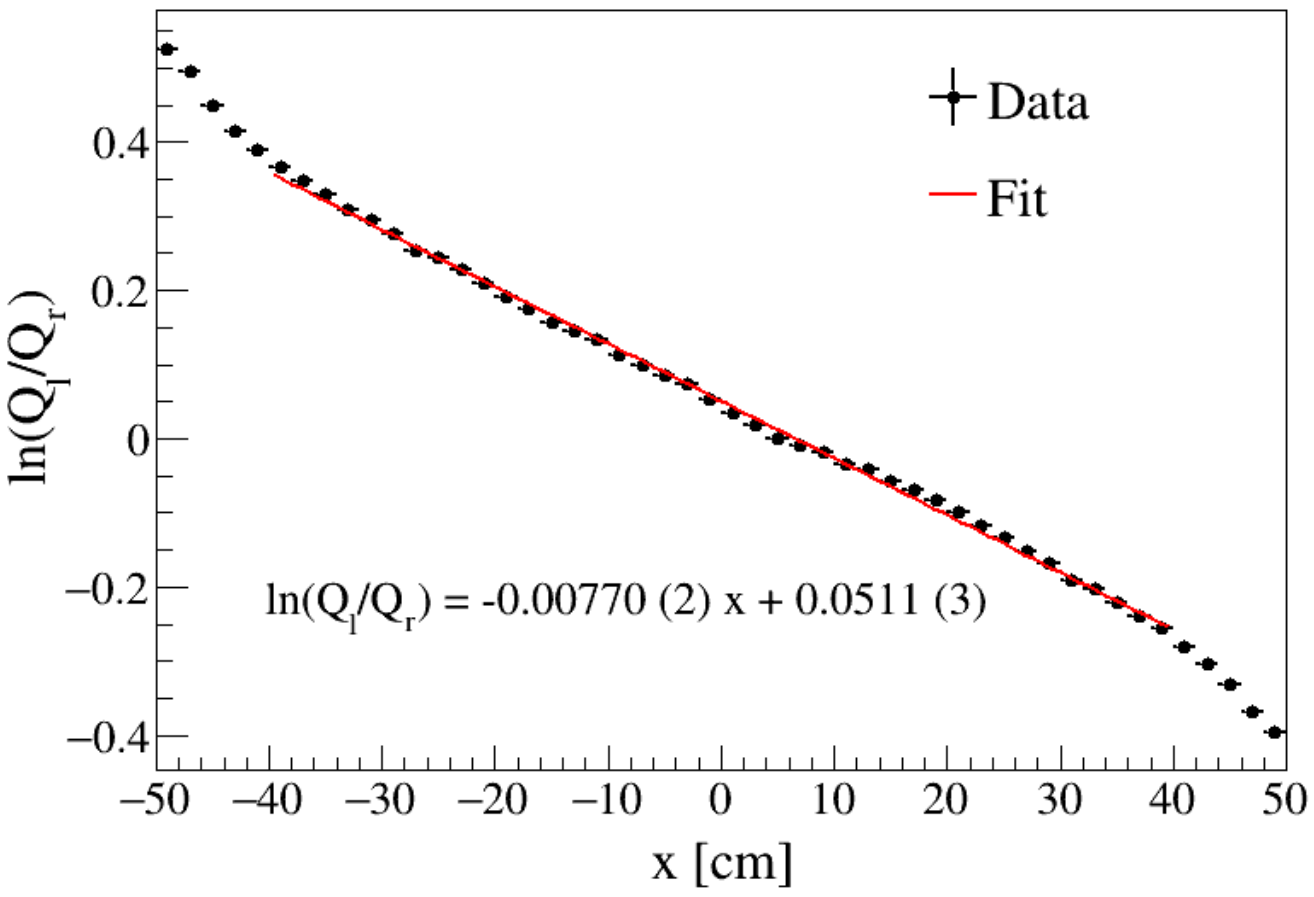

Figure 10: $\ln(Q_l/Q_r)$ as a function of the hit position $x$, used for determining the attenuation length $\lambda$ (detector #1 shown as an example). The vertical error bars represent the uncertainties of these fitted centroids. The fit was performed over the central 80 cm region of the detector unit, because scintillation signals generated near the bar ends may follow different propagation conditions, such as fewer reflections, and could thus introduce systematic errors in the attenuation-length determination.

**Table 4: Attenuation length $\lambda$ for each detector unit obtained from fits over the central 80 cm. The quoted uncertainties are statistical uncertainties. The additional fitting-range dependence of approximately 3%,**

**discussed in Section 3.4, is not included.**

| Detector Unit | $\lambda$ [cm] |
| --- | --- |
| #1 | 259.7 ± 0.5 |
| #2 | 256.2 ± 0.5 |
| #3 | 253.9 ± 0.5 |
| #4 | 249.5 ± 0.5 |

## 4. Conclusion

A prototype neutron detector array based on BC408 plastic scintillators and carrier boards equipped with multiple SiPMs was constructed and tested using cosmic rays. Position calibration and performance evaluation were carried out for the four detector units. By averaging the timing signals from four SiPMs at one end of the plastic scintillator, the best single-end timing resolution reached 93(2) ps, and the best position resolution reached 0.98(2) cm, representing a significant improvement over the single-SiPM readout case [27]. Although the four-SiPM configuration increases the sensor and electronics-channel counts relative to single-SiPM readout, the low cost of SiPMs and the high integration of the ASIC-based electronics make this approach economically attractive. Even with four SiPMs per end, the readout is expected to remain substantially less expensive than conventional PMT-based readout with separate digitization electronics, providing a favorable balance between cost and resolution for large-scale implementation. The detector units also exhibited attenuation lengths of around 250 cm, indicating good light-transport performance. Overall, the prototype achieves high timing and position resolution, demonstrating the feasibility of the SiPM-ASIC readout concept for a future large-scale neutron detector array such as AMDA.

In addition to the detector performance itself, several methodological developments were established in this work, including an iterative technique for time-walk correction and a signal-combination scheme based on multiple SiPMs at each bar end that substantially improves the resolution. The consistent results obtained for all four detector units demonstrate good reproducibility of the detector fabrication and readout performance. These results provide a sound technical basis and useful guidance for the future construction and calibration of the full AMDA system and other large-scale multi-neutron detector arrays.

### Acknowledgments

This work was supported by the National Key R&D Program of China (Grants No. 2022YFA1605100 and No. 2023YFE0101500), the National Natural Science Foundation of China (Grant No. 12275006), the State Key Laboratory of Nuclear Physics and Technology, Peking University (Grants Nos. NPT2024ZX01 and NPT2025ZX02).